 \documentclass[final,5p,times,twocolumn,sort&compress]{elsarticle}

\usepackage[T1]{fontenc}
\usepackage [latin1]{inputenc}
\usepackage{amssymb,bm}
\usepackage{lipsum}
\usepackage{amsmath}
\usepackage{hyperref}
\usepackage{microtype}
\usepackage{slashed}

\journal{Physics Letters B}

\begin{document}

\begin{frontmatter}



\title{To Be Hermitian or Not to Be: Physical Spinor Duals and Electromagnetic Observables in a Non-Hermitian Dirac Theory}


\author[first,second]{Luis B. Castro}\ead{lrb.castro@ufma.br}
\affiliation[first]{organization={Programa de P\'{o}s-gradua\c{c}\~{a}o em F\'{i}sica, Universidade Federal do Maranh\~{a}o},
            addressline={Campus Universit\'{a}rio do Bacanga}, 
            city={S\~{a}o Lu\'{i}s},
            postcode={65080-805}, 
            state={MA},
            country={Brazil}}
\affiliation[second]{organization={Coordena\c{c}\~{a}o do Curso de F\'{i}sica - Bacharelado, Universidade Federal do Maranh\~{a}o},
            addressline={Campus Universit\'{a}rio do Bacanga}, 
            city={S\~{a}o Lu\'{i}s},
            postcode={65080-805}, 
            state={MA},
            country={Brazil}}

\begin{abstract}
We revisit electromagnetic observables in a Dirac theory with an anti-Hermitian axial mass and vector--axial couplings, using the physical inner product and metric-compatible spinor duals. For prescribed real external fields, a similarity transformation yields a Hermitian one-particle Hamiltonian with physical mass $M=\sqrt{m^2-\mu^2}$ when $m^2>\mu^2$. Physical Born amplitudes show that the apparent mixing between vector and axial couplings produced by the conventional Dirac adjoint is absent, while the purely vectorial sector reproduces Mott Coulomb scattering. In the axial sector, the electrostatic interaction is parity odd and time-reversal even, excluding its identification with a permanent electric dipole moment. Likewise, a toroidal rewriting of the magnetic interaction does not establish an independent electromagnetic toroidal moment. These distinctions limit the phenomenological constraints that can be inferred from electromagnetic moments and hydrogenic spectra without additional atomic or interacting-theory calculations.
\end{abstract}




\end{frontmatter}




\section{Introduction}
\label{sec:introduction}

Hermiticity provides the familiar framework for probability conservation in quantum mechanics, but it is not the only setting in which a consistent time evolution can be defined. For suitable non-Hermitian Hamiltonians, a positive metric supplies a physical inner product that differs from the conventional one~\cite{JMP43:3944:2002,JPA59:03LT01:2026,PRD109:065012:2024}. In a relativistic fermion theory, this distinction has consequences beyond the energy spectrum: transition matrix elements must be formed with left spinors compatible with the same inner product. The interpretation of an electromagnetic interaction thus depends not only on its operator form, but also on the prescription used to evaluate its matrix elements~\cite{PRD106:065003:2022}.

A particularly useful example is the Dirac theory with an anti-Hermitian axial mass term and both vector and axial-vector couplings~\cite{JHEP2015:111:2015}. Its real-spectrum domain, relation to Hermitian Hamiltonians, and conserved quantities have been examined using similarity transformations and non-Hermitian field-theory methods~\cite{JPA48:185403:2015,PRD96:065027:2017,PRD106:065003:2022}. These developments provide the ingredients for a physical treatment of fermionic states. When vector and axial-vector interactions are both present, however, the current governing probability conservation and the current coupled to an external potential need not obey the same conservation law. Their roles must therefore be distinguished before assigning an electromagnetic meaning to terms in an effective Hamiltonian.

This question became especially relevant following the nonrelativistic analysis by Bufalo and Xavier~\cite{PLB860:139167:2025}, who identified electric-dipole and toroidal contributions associated with the non-Hermitian mass term and discussed their phenomenological implications. Later studies addressed thermal electron--positron annihilation and Bhabha scattering~\cite{EPJP140:279:2025,JSAPC5:100324:2026}. The nonrelativistic results invite a closer examination of the link between the coefficients in a low-energy expansion and independently measurable electromagnetic moments. In particular, does an interaction obtained with the conventional Dirac adjoint retain the same physical meaning when matrix elements are evaluated with the metric-compatible spinor dual? Answering this requires more than matching the appearance of operators: electric-dipole interactions have characteristic discrete symmetries~\cite{AP318:119:2005}, while a toroidal or anapole interpretation must respect the current structure of a physical electromagnetic vertex~\cite{RMP87:531:2015}.

We address these issues by applying established methods of non-Hermitian quantum mechanics to the calculation and interpretation of electromagnetic observables. A central requirement is that the physical inner product be used consistently in the evaluation of matrix elements, rather than identifying physical moments solely from the operator structure of a nonrelativistic expansion. This allows us to distinguish genuine effects of vector and axial-vector interactions from apparent contributions associated with the conventional Dirac adjoint. Our contribution is therefore a systematic examination of the electromagnetic implications of using the physical dual throughout the calculation.

Several complementary tests then become available. The purely vector limit can be checked against ordinary Dirac scattering, while the axial interaction can be examined through its momentum dependence, discrete symmetries, and current-conservation properties. These criteria also determine what can legitimately be inferred from hydrogenic spectra and precision measurements of electromagnetic moments. We work with one-particle dynamics in prescribed real external fields; establishing radiative predictions in a fully quantized, gauge-consistent interacting theory lies beyond that scope.

The remainder of this Letter is organized as follows. Section~\ref{sec:framework} introduces the non-Hermitian Dirac model, establishes its similarity transformation and physical metric, and constructs the conserved current and metric-compatible spinor duals. Section~\ref{sec:scattering} uses this framework to formulate physical scattering amplitudes and derive the vector and axial-vector interactions in the nonrelativistic limit. Section~\ref{sec:electromagnetic-observables} examines the purely vectorial sector, the conservation properties of the axial current, and the interpretation of the electrostatic and magnetic interactions in terms of electric-dipole and toroidal moments. Section~\ref{sec:phenomenological-implications} considers the consequences for hydrogen spectroscopy and for experimental constraints inferred from electromagnetic moments. Finally, Sec.~\ref{sec:conclusions} summarizes our findings and discusses possible extensions.

\section{General framework and Hermitian equivalence}
\label{sec:framework}

\subsection{General non-Hermitian Dirac model}
\label{subsec:general-model}

Fermionic theories with a non-Hermitian mass operator can support a real energy spectrum within a restricted parameter domain. An example is the Dirac model investigated by Alexandre, Bender, and Millington~\cite{JHEP2015:111:2015}, in which a term proportional to $\gamma^5$ supplements the scalar mass and the fermion interacts through vector and axial-vector couplings. Bufalo and Xavier~\cite{PLB860:139167:2025} subsequently examined the nonrelativistic electromagnetic properties of this model. We consider the relativistic theory in a prescribed external four-potential $A_\mu$, retaining both vector and axial-vector couplings. The corresponding Lagrangian density reads
\begin{equation}
\mathcal{L}=\bar\psi\bigl(i\gamma^\mu\partial_\mu-m-\mu\gamma^5\bigr)\psi
-\bar\psi\gamma^\mu(g_v+g_a\gamma^5)\psi A_\mu\,.
\label{eq:lagrangian}
\end{equation}
Here $\psi$ is a four-component Dirac field and $A_\mu$ is a prescribed external four-potential. The real constants $m$ and $\mu$ multiply the scalar and axial mass terms, respectively, while $g_v$ and $g_a$ denote the vector and axial-vector couplings. We adopt $g^{\mu\nu}=\mathrm{diag}(1,-1,-1,-1)$, $\gamma^5=i\gamma^0\gamma^1\gamma^2\gamma^3$ and the conventional Dirac adjoint $\bar\psi=\psi^\dagger\gamma^0$ in Eq.~\eqref{eq:lagrangian}. With these conventions, the scalar, vector, and axial-vector bilinears are Hermitian, whereas the axial mass bilinear $\bar\psi\gamma^5\psi$ is anti-Hermitian, since $(\gamma^5)^\dagger=\gamma^5$ and $\{\gamma^5,\gamma^0\}=0$.

Varying the action with respect to the independent left spinor gives the non-Hermitian Dirac equation for $\psi$,
\begin{equation}
\bigl[i\gamma^\mu\partial_\mu-m-\mu\gamma^5
-\gamma^\mu(g_v+g_a\gamma^5)A_\mu\bigr]\psi=0\,.
\label{eq:dirac-nh}
\end{equation}
The range of mass parameters compatible with real fermion energies can be determined from the free-particle spectrum. Setting $A_\mu=0$ in Eq.~\eqref{eq:dirac-nh} isolates the mass-dependent dynamics, and a plane-wave solution $\psi(x)=u(p)e^{-ip\cdot x}$ then satisfies $(\slashed p-m-\mu\gamma^5)u(p)=0$. The anticommutation relation $\{\gamma^5,\gamma^\mu\}=0$ leads to the dispersion relation
\begin{equation}
 p^2=m^2-\mu^2\,.
\label{eq:dispersion}
\end{equation}
The free energy therefore satisfies $E_{\mathbf p}^2=\mathbf p^2+M^2$, where $M=\sqrt{m^2-\mu^2}$. We restrict the analysis to a real, strictly positive dispersion mass $M$, so that $m^2>\mu^2$. With $m>0$ as the scalar-mass convention, this condition is equivalent to $|\mu|<m$ and excludes the boundary $M=0$.

A real free-particle spectrum does not, by itself, imply that the operator governing time evolution is Hermitian. To examine the Hamiltonian structure in the presence of the external field, we multiply Eq.~\eqref{eq:dirac-nh} by $\gamma^0$, thereby isolating the time derivative and obtaining the Schr\"odinger form $i\partial_t\psi=H\psi$. The corresponding Hamiltonian is
\begin{equation}
H=\bm\alpha\cdot\mathbf p+\beta(m+\mu\gamma^5)
+(g_v+g_a\gamma^5)\bigl(\phi-\bm\alpha\cdot\mathbf A\bigr)\,,
\label{eq:hamiltonian-nh}
\end{equation}
where $\beta=\gamma^0$, $\bm\alpha=\gamma^0\bm\gamma$, $\mathbf p=-i\bm\nabla$ and $A^\mu=(\phi,\mathbf A)$. We take the background potentials to be real and the model parameters to be spacetime independent. The kinetic term and the scalar mass term are Hermitian, while $\beta\gamma^5$ is anti-Hermitian because $\{\beta,\gamma^5\}=0$. Since $[\alpha^i,\gamma^5]=0$, the vector and axial-vector interactions are also Hermitian for real potentials and couplings. The non-Hermiticity of $H$ is therefore confined to the axial mass term.

\subsection{Similarity transformation and physical metric}
\label{subsec:similarity-metric}

The mass-dependent term of the Hamiltonian in Eq.~\eqref{eq:hamiltonian-nh}, $\beta(m+\mu\gamma^5)$, contains the axial contribution responsible for its non-Hermiticity. Since $\gamma^5$ anticommutes with $\beta$ but commutes with $\alpha^i$ and the interaction operator, it can generate a similarity transformation that changes the mass-dependent term without modifying the kinetic and interaction contributions. This construction follows the established treatment of non-Hermitian Dirac Hamiltonians~\cite{JPA48:185403:2015,PRD106:065003:2022}. We introduce
\begin{equation}
\Omega=\exp\!\left(\frac{\theta}{2}\gamma^5\right),
\label{eq:similarity-operator}
\end{equation}
where $\theta$ is a real parameter to be fixed by eliminating the axial mass contribution. The anticommutation of $\beta$ and $\gamma^5$ gives $\Omega\beta\Omega^{-1}=\beta e^{-\theta\gamma^5}$. Consequently, the coefficient of $\beta\gamma^5$ in the transformed mass-dependent term is $\mu\cosh\theta-m\sinh\theta$. Requiring this coefficient to vanish determines $\tanh\theta=\mu/m$, which is real in the domain $|\mu|<m$. The remaining mass contribution is $\beta M$, where $M=\sqrt{m^2-\mu^2}$ is the positive dispersion mass. Since $\Omega$ commutes with the kinetic and interaction operators, the similarity transformation $h=\Omega H\Omega^{-1}$ gives
\begin{equation}
h=\bm\alpha\cdot\mathbf p+\beta M+(g_v+g_a\gamma^5)\bigl(\phi-\bm\alpha\cdot\mathbf A\bigr)\,.
\label{eq:hermitian-hamiltonian}
\end{equation}
All terms in $h$ are Hermitian for real background potentials and couplings.

The similarity transformation is not unitary, so the conventional inner product of the original spinors is not preserved by the change of representation. Writing $\chi=\Omega\psi$, the standard norm of $\chi$ becomes $\int d^3x\,\psi^\dagger\Omega^\dagger\Omega\psi$ when expressed in terms of $\psi$. The transformed norm thus induces a positive metric $\eta=\Omega^\dagger\Omega=e^{\theta\gamma^5}$ in the original representation~\cite{JMP43:3944:2002,PRD106:065003:2022}. Using $\cosh\theta=m/M$ and $\sinh\theta=\mu/M$, we obtain
\begin{equation}
\eta=\frac{m+\mu\gamma^5}{M}\,.
\label{eq:physical-metric}
\end{equation}
Because $\gamma^5$ has eigenvalues $\pm1$, the eigenvalues of $\eta$ are $e^{\pm\theta}$, both strictly positive in the domain $|\mu|<m$. Thus $\int d^3x\,\psi^\dagger\eta\psi$ defines a positive norm and agrees with the conventional norm of the transformed state $\chi$. The metric reduces to the identity when $\mu=0$.

The Hermiticity of $h$, together with $h=\Omega H\Omega^{-1}$, gives the adjointness relation defining $\eta$-pseudo-Hermiticity
\begin{equation}
H^\dagger\eta=\eta H\,.
\label{eq:pseudo-hermiticity}
\end{equation}
For spacetime-independent mass parameters, $\eta$ is time independent. Equation~\eqref{eq:pseudo-hermiticity} then guarantees that the $\eta$-norm is conserved under $i\partial_t\psi=H\psi$, even when the prescribed real external potentials depend on time.

\subsection{Conserved current and physical spinor duals}
\label{subsec:currents-duals}

The conservation of the $\eta$-norm established by Eq.~\eqref{eq:pseudo-hermiticity} has a local form because the Hermitian Hamiltonian in Eq.~\eqref{eq:hermitian-hamiltonian} contains the standard first-order Dirac kinetic operator and a Hermitian interaction potential. For the transformed spinor $\chi=\Omega\psi$, the equation $i\partial_t\chi=h\chi$ and its Hermitian adjoint give
\begin{equation}
\partial_t(\chi^\dagger\chi)
+\bm\nabla\cdot(\chi^\dagger\bm\alpha\chi)=0\,.
\label{eq:continuity-hermitian}
\end{equation}
The transformation $\Omega$ is spacetime independent and commutes with the matrices $\alpha^i$. Consequently, both the probability density and its flux can be expressed in the original spinor representation using the metric of Eq.~\eqref{eq:physical-metric}. The resulting current is
\begin{equation}
J_\eta^\mu=\psi^\dagger\eta\alpha^\mu\psi
=\frac{m}{M}j_V^\mu+\frac{\mu}{M}j_A^\mu\,,
\label{eq:metric-current}
\end{equation}
where $\alpha^\mu=\gamma^0\gamma^\mu$, with $\alpha^0=I_4$ denoting the identity matrix in spinor space, while $j_V^\mu=\bar\psi\gamma^\mu\psi$ and $j_A^\mu=\bar\psi\gamma^\mu\gamma^5\psi$ are the conventional vector and axial-vector bilinears. Equation~\eqref{eq:continuity-hermitian} then implies $\partial_\mu J_\eta^\mu=0$. Its time component $J_\eta^0=\psi^\dagger\eta\psi$ is nonnegative and is strictly positive wherever $\psi$ is nonzero, consistently with the positive metric established in Eq.~\eqref{eq:physical-metric}~\cite{JPA48:185403:2015,PRD96:065027:2017}.

The two conventional currents entering Eq.~\eqref{eq:metric-current} are not separately conserved for a generic axial mass. Using Eq.~\eqref{eq:dirac-nh} together with its conventional Hermitian adjoint gives $\partial_\mu j_V^\mu=-2i\mu\bar\psi\gamma^5\psi$ and $\partial_\mu j_A^\mu=2im\bar\psi\gamma^5\psi$. Their contributions cancel in $J_\eta^\mu$. By contrast, treating $\psi$ and $\bar\psi$ as independent fields in the variational principle yields a formally conserved vector Noether current on shell. For $\mu\neq0$, this result does not contradict the nonzero divergence of the conventional vector current, since the variational equation for the independent left field differs from the Hermitian adjoint of the Dirac equation~\cite{PRD96:065027:2017}.

The conservation of probability does not imply that the current coupled to the external potential is conserved. In the Hermitian representation, this interaction current is $J_{\mathrm{int}}^\mu=\bar\chi\gamma^\mu(g_v+g_a\gamma^5)\chi$. The vector current of a Dirac field with mass $M$ is conserved, whereas the divergence of its axial-vector current is proportional to the mass. Therefore,
\begin{equation}
\partial_\mu J_{\mathrm{int}}^\mu
=2iMg_a\bar\chi\gamma^5\chi\,.
\label{eq:interaction-current-divergence}
\end{equation}
Thus $J_\eta^\mu$ is the conserved probability current, while $J_{\mathrm{int}}^\mu$ characterizes the coupling to the prescribed field and need not be conserved for $g_a\ne0$.

The positive inner product also fixes the dual associated with a right spinor. Since the standard inner product of $\chi$ is represented by the $\eta$-inner product of $\psi$, the corresponding Dirac-type dual in the original representation is
\begin{equation}
\widetilde{\bar\psi}=\psi^\dagger\eta\gamma^0
=\bar\chi\Omega^{-1}\,,
\label{eq:physical-field-dual}
\end{equation}
where $\bar\chi=\chi^\dagger\gamma^0$. The second equality follows from $\Omega^\dagger=\Omega$ and $\{\gamma^0,\gamma^5\}=0$. In particular, $J_\eta^\mu=\widetilde{\bar\psi}\gamma^\mu\psi$, so the conserved current and the metric-compatible dual follow from the same inner product. This construction is consistent with the biorthogonal treatment of non-Hermitian Dirac spinors~\cite{PRD106:065003:2022}.

For free positive-energy states, let $U_s(p)$ be conventional Dirac spinors of mass $M$, satisfying $(\slashed p-M)U_s(p)=0$, and set $u_s(p)=\Omega^{-1}U_s(p)$. Their metric-compatible duals are then
\begin{equation}
\widetilde{\bar u}_s(p)=\bar U_s(p)\Omega^{-1}\,.
\label{eq:physical-spinor-dual}
\end{equation}
With the normalization $U_s^\dagger(p)U_{s'}(p)=2E_{\mathbf p}\delta_{ss'}$, the original spinors satisfy $u_s^\dagger(p)\eta u_{s'}(p)=2E_{\mathbf p}\delta_{ss'}$. For $\mu\ne0$, the metric-compatible dual generally differs from the conventional adjoint $\bar u_s=u_s^\dagger\gamma^0$. This distinction must be retained when evaluating spinor bilinears in the non-Hermitian representation.

\section{Physical scattering amplitudes and nonrelativistic reduction}
\label{sec:scattering}

\subsection{Metric-compatible scattering amplitudes}
\label{subsec:metric-amplitudes}

The positive inner product that ensures conservation of probability also determines the matrix elements of an interaction with a prescribed external field. Let $V=(g_v+g_a\gamma^5)(\phi-\bm\alpha\cdot\mathbf A)$ denote the interaction contribution to the Hamiltonian in Eq.~\eqref{eq:hamiltonian-nh}. A transition between free states $\psi_i$ and $\psi_f$ is then evaluated using $\langle\psi_f,V\psi_i\rangle_\eta$, rather than the conventional inner product. Because the similarity transformation commutes with $V$, the identification $\chi=\Omega\psi$ gives
\begin{equation}
\langle\psi_f,V\psi_i\rangle_\eta
=\langle\chi_f,V\chi_i\rangle\,.
\label{eq:scattering-metric-element}
\end{equation}
The relation is exact for the real, prescribed background and the constant couplings considered here. It follows from the established metric-compatible construction of the fermionic states~\cite{PRD106:065003:2022}.

For a time-independent external field, incoming and outgoing free fermions have equal energies. We describe the positive-energy states by $\psi_{\mathbf p,s}(x)=N_{\mathbf p}u_s(p)e^{-ip\cdot x}$, where $p^\mu=(E_{\mathbf p},\mathbf p)$, $E_{\mathbf p}=\sqrt{\mathbf p^2+M^2}$ and $N_{\mathbf p}=[(2\pi)^3 2E_{\mathbf p}]^{-1/2}$. The normalization $u_s^\dagger(p)\eta u_{s'}(p)=2E_{\mathbf p}\delta_{ss'}$ established in Sec.~\ref{subsec:currents-duals} then gives the usual delta-function normalization of momentum eigenstates in the physical inner product. Writing the transferred three-momentum as $\mathbf q=\mathbf p'-\mathbf p$ and the Fourier transform as $\widetilde A_\mu(\mathbf q)=\int d^3x\,e^{-i\mathbf q\cdot\mathbf x}A_\mu(\mathbf x)$, the first-order Born matrix element takes the form
\begin{equation}
\langle\mathbf p',s'|V|\mathbf p,s\rangle_\eta
=N_{\mathbf p'}N_{\mathbf p}\,
\widetilde{\bar u}_{s'}(p')\Gamma^\mu u_s(p)
\widetilde A_\mu(\mathbf q)\,.
\label{eq:metric-born-element}
\end{equation}
where $\Gamma^\mu=\gamma^\mu(g_v+g_a\gamma^5)$ and $\widetilde{\bar u}$ denotes the metric-compatible dual of Eq.~\eqref{eq:physical-spinor-dual}. The time integral of the interaction contributes the energy-conserving factor $-2\pi i\,\delta(E_{\mathbf p'}-E_{\mathbf p})$ to the first-order scattering matrix. This is the same external-field Born procedure used in ordinary Dirac theory and in the analysis of Bufalo and Xavier~\cite{PLB860:139167:2025}; the physical inner product specifies which left spinor enters the matrix element.

The spinor transformation makes the relation between the two representations explicit. Substituting $u_s(p)=\Omega^{-1}U_s(p)$ and $\widetilde{\bar u}_{s'}(p')=\bar U_{s'}(p')\Omega^{-1}$, the anticommutation of $\gamma^5$ with $\gamma^\mu$ implies $\Omega^{-1}\gamma^\mu=\gamma^\mu\Omega$. Since $\Omega$ also commutes with $g_v+g_a\gamma^5$, we have $\Omega^{-1}\Gamma^\mu\Omega^{-1}=\Gamma^\mu$ and hence
\begin{equation}
\widetilde{\bar u}_{s'}(p')\Gamma^\mu u_s(p)
=\bar U_{s'}(p')\Gamma^\mu U_s(p)\,.
\label{eq:metric-amplitude-equivalence}
\end{equation}
Both vector and axial-vector couplings are retained in this identity. For the incoming plane-wave state $\psi_{\mathbf p,s}$, the incident probability flux is obtained from the spatial components of the conserved current $J_\eta^\mu=\bar\chi\gamma^\mu\chi$. Using the standard normalization $\bar U_s(p)\gamma^\mu U_s(p)=2p^\mu$, the flux-to-density ratio is $|\mathbf p|/E_{\mathbf p}$ in both representations. Thus the first-order scattering matrix elements and their flux normalization agree with those of the Hermitian Hamiltonian for the specified external field. The result relies on the metric-compatible dual and does not identify it with the conventional Dirac adjoint of $u_s$.

\subsection{Nonrelativistic reduction of vector and axial-vector currents}
\label{subsec:nonrelativistic-currents}

The equality of matrix elements in Eq.~\eqref{eq:metric-amplitude-equivalence} allows the nonrelativistic reduction to be performed using conventional Dirac spinors of mass $M$. In the absence of the external field, the Hermitian Hamiltonian in Eq.~\eqref{eq:hermitian-hamiltonian} gives the free Dirac equation $(\slashed p-M)U_s(p)=0$. Writing $U_s=(\varphi_s,\zeta_s)^T$ in the Dirac representation, its lower two-component spinor satisfies $\zeta_s=(\bm\sigma\cdot\mathbf p)\varphi_s/(E_{\mathbf p}+M)$. With $\varphi_s=\sqrt{E_{\mathbf p}+M}\,\xi_s$, the positive-energy solution becomes
\begin{equation}
U_s(p)=\sqrt{E_{\mathbf p}+M}\begin{pmatrix}
\xi_s\\[2pt]
\dfrac{\bm\sigma\cdot\mathbf p}{E_{\mathbf p}+M}\xi_s
\end{pmatrix}\,,
\label{eq:nr-dirac-spinor}
\end{equation}
where $\xi_s$ is a two-component Pauli spinor satisfying $\xi_s^\dagger\xi_{s'}=\delta_{ss'}$ and $\bm\sigma$ denotes the Pauli matrices. This choice gives $U_s^\dagger(p)U_{s'}(p)=2E_{\mathbf p}\delta_{ss'}$. The reduction follows the standard positive-energy Dirac and Pauli-spinor procedure~\cite{PESKIN1995,PLB860:139167:2025}.

For momenta small compared with $M$, the lower components of Eq.~\eqref{eq:nr-dirac-spinor} are suppressed by one power of the momentum. We retain the leading nonvanishing contribution to each component of the vector and axial-vector currents. The temporal vector bilinear is dominated by the product of the upper Pauli components, while the spatial component couples upper and lower components. Using the transferred three-momentum $\mathbf q=\mathbf p'-\mathbf p$ introduced in Sec.~\ref{subsec:metric-amplitudes} and defining $\mathbf P=\mathbf p'+\mathbf p$, the Pauli identity $\sigma^i\sigma^j=\delta^{ij}I_2+i\epsilon^{ijk}\sigma^k$, with $\epsilon^{123}=+1$, reduces $\sigma^i(\bm\sigma\cdot\mathbf p)+(\bm\sigma\cdot\mathbf p')\sigma^i$ to $P^i-i\epsilon^{ijk}q^j\sigma^k$. The temporal and spatial vector bilinears are
\begin{equation}
\widetilde{\bar u}_{s'}(p')\gamma^0u_s(p)
=2M\,\xi_{s'}^\dagger\xi_s+O(k^2/M)\,,
\label{eq:nr-vector-time}
\end{equation}
\begin{equation}
\widetilde{\bar u}_{s'}(p')\gamma^i u_s(p)
=\xi_{s'}^\dagger\!\left(P^i-i\epsilon^{ijk}q^j\sigma^k\right)\!\xi_s
+O(k^3/M^2)\,,
\label{eq:nr-vector-space}
\end{equation}
where $k=\max(|\mathbf p|,|\mathbf p'|)\ll M$. For the axial-vector current, $\gamma^5$ interchanges the upper and lower Pauli components in the Dirac representation. Its temporal component therefore receives its leading contribution from mixed upper--lower products, whereas the spatial component contains a dominant contribution from the upper components. This gives
\begin{equation}
\widetilde{\bar u}_{s'}(p')\gamma^0\gamma^5u_s(p)
=\xi_{s'}^\dagger\bm\sigma\cdot\mathbf P\,\xi_s
+O(k^3/M^2)\,,
\label{eq:nr-axial-time}
\end{equation}
\begin{equation}
\widetilde{\bar u}_{s'}(p')\gamma^i\gamma^5u_s(p)
=2M\,\xi_{s'}^\dagger\sigma^i\xi_s+O(k^2/M)\,.
\label{eq:nr-axial-space}
\end{equation}
The temporal vector component is dominated by the spin-independent density, while its spatial component contains both the momentum-dependent convection current and a spin term proportional to the transferred momentum. The axial-vector current has the complementary leading structure: its spatial component measures the spin polarization, whereas its temporal component is linear in the sum of the incoming and outgoing momenta. The four bilinears in Eqs.~\eqref{eq:nr-vector-time}--\eqref{eq:nr-axial-space} determine the physical interaction current after multiplication by $g_v$ and $g_a$, respectively.

For comparison with the nonrelativistic matrix elements obtained using the conventional Dirac adjoint, the distinction between the two left spinors can be made explicit. The identity $\bar u_{s'}(p')=\bar U_{s'}(p')\Omega$ gives
\begin{equation}
\bar u_{s'}(p')\Gamma^\mu u_s(p)
=\bar U_{s'}(p')\gamma^\mu
(\widetilde g_v+\widetilde g_a\gamma^5)U_s(p)\,,
\label{eq:nr-conventional-transformed}
\end{equation}
where $\widetilde g_v=(mg_v-\mu g_a)/M$ and $\widetilde g_a=(mg_a-\mu g_v)/M$. Applying the same Pauli reduction, the conventional bilinears contracted with the interaction vertex become
\begin{equation}
\bar u_{s'}(p')\Gamma^0u_s(p)
=\xi_{s'}^\dagger\!\left(2C+\frac{D}{M}\bm\sigma\cdot\mathbf P\right)\!\xi_s
+O(k^2/M)\,,
\label{eq:nr-conventional-time}
\end{equation}
\begin{equation}
\bar u_{s'}(p')\Gamma^iu_s(p)
=\xi_{s'}^\dagger\!\left[\frac{C}{M}\left(P^i-i\epsilon^{ijk}q^j\sigma^k\right)+2D\sigma^i\right]\!\xi_s
+O(k^2/M)\,,
\label{eq:nr-conventional-space}
\end{equation}
where $C=mg_v-\mu g_a$ and $D=mg_a-\mu g_v$. These expressions reproduce the combinations of conventional bilinears reported by Bufalo and Xavier~\cite{PLB860:139167:2025}, within the stated momentum expansion. Their coefficients differ from those of the metric-compatible interaction current because the conventional adjoint $\bar u$ is not the dual $\widetilde{\bar u}$ fixed by the physical inner product. The Born interaction can therefore be reconstructed from Eqs.~\eqref{eq:nr-vector-time}--\eqref{eq:nr-axial-space} while keeping this distinction explicit.

\subsection{Born interaction and effective nonrelativistic operator}
\label{subsec:born-operator}

The spinor bilinears obtained in Sec.~\ref{subsec:nonrelativistic-currents} can now be inserted into the physical Born matrix element of Eq.~\eqref{eq:metric-born-element}. Factoring out the plane-wave normalization, we define the momentum-space interaction kernel by
\begin{equation}
\begin{aligned}
\mathcal K_{\eta,s's}(\mathbf p',\mathbf p)
&=(2\pi)^3\langle\mathbf p',s'|V|\mathbf p,s\rangle_\eta\\
&=\frac{\bar U_{s'}(p')\Gamma^\mu U_s(p)}
{\sqrt{2E_{\mathbf p'}\,2E_{\mathbf p}}}\,
\widetilde A_\mu(\mathbf q)\,.
\end{aligned}
\label{eq:physical-born-kernel}
\end{equation}
The second equality follows from Eq.~\eqref{eq:metric-amplitude-equivalence} and uses the same normalization in the two representations. With $\widetilde A_\mu=(\widetilde\phi,-\widetilde{\mathbf A})$ and the Fourier convention of Sec.~\ref{subsec:metric-amplitudes}, the magnetic field satisfies $\widetilde{\mathbf B}(\mathbf q)=i\mathbf q\times\widetilde{\mathbf A}(\mathbf q)$. For $k\ll M$, the normalization factor is $1/\sqrt{2E_{\mathbf p'}2E_{\mathbf p}}=1/(2M)+O(k^2/M^3)$. Inserting Eqs.~\eqref{eq:nr-vector-time}--\eqref{eq:nr-axial-space} and retaining terms through first order in $k/M$ gives
\begin{equation}
\begin{aligned}
\mathcal K_{\eta,s's}(\mathbf p',\mathbf p)\simeq
\xi_{s'}^\dagger\Bigg[&g_v\widetilde\phi
-\frac{g_v}{2M}\bigl(\mathbf P\cdot\widetilde{\mathbf A}
+\bm\sigma\cdot\widetilde{\mathbf B}\bigr)\\
&+g_a\left(\frac{\bm\sigma\cdot\mathbf P}{2M}\widetilde\phi
-\bm\sigma\cdot\widetilde{\mathbf A}\right)\Bigg]\xi_s\,.
\end{aligned}
\label{eq:physical-born-kernel-nr}
\end{equation}
All Fourier-transformed fields in Eq.~\eqref{eq:physical-born-kernel-nr} are evaluated at $\mathbf q=\mathbf p'-\mathbf p$. The approximation retains the leading spin-independent and axial spin terms together with the first momentum-dependent contributions; corrections of relative order $k^2/M^2$ to the leading terms are not included.

Between plane waves, the anticommutators $\{p_i,A_i\}$ and $\{\bm\sigma\cdot\mathbf p,\phi\}$ yield $P_i\widetilde A_i(\mathbf q)$ and $(\bm\sigma\cdot\mathbf P)\widetilde\phi(\mathbf q)$, respectively. Thus the kernel in Eq.~\eqref{eq:physical-born-kernel-nr} corresponds to the position-space interaction operator
\begin{equation}
\begin{aligned}
V_{\mathrm{Born}}={}&g_v\phi
-\frac{g_v}{2M}\sum_i\{p_i,A_i\}
-\frac{g_v}{2M}\bm\sigma\cdot\mathbf B\\
&+g_a\left[\frac{1}{2M}\{\bm\sigma\cdot\mathbf p,\phi\}
-\bm\sigma\cdot\mathbf A\right]\,,
\end{aligned}
\label{eq:physical-born-operator}
\end{equation}
where $\mathbf p=-i\bm\nabla$ is the momentum operator and $\mathbf B=\bm\nabla\times\mathbf A$. The corresponding nonrelativistic Hamiltonian is $H_{\mathrm{NR}}=\mathbf p^2/(2M)+V_{\mathrm{Born}}$ at the stated order and to first order in the prescribed external field. For real potentials, the anticommutators ensure the Hermiticity of the momentum-dependent terms in the standard Pauli inner product. For an electrostatic potential, with $\mathbf E=-\bm\nabla\phi$, the axial contribution in Eq.~\eqref{eq:physical-born-operator} satisfies
\begin{equation}
\{\bm\sigma\cdot\mathbf p,\phi\}
=2\phi\,\bm\sigma\cdot\mathbf p
+i\bm\sigma\cdot\mathbf E\,.
\label{eq:axial-electrostatic-anticommutator}
\end{equation}
The term proportional to $i\bm\sigma\cdot\mathbf E$ has the electric-field structure identified in Eq.~(15) of Bufalo and Xavier~\cite{PLB860:139167:2025}. In the metric-compatible reduction, however, it is accompanied by the momentum-dependent contribution, and the complete anticommutator defines the Hermitian interaction.

The coefficients of Eq.~\eqref{eq:physical-born-operator} are the original vector and axial-vector couplings $g_v$ and $g_a$, with the axial mass entering through the physical mass $M$. As shown by Eqs.~\eqref{eq:nr-conventional-transformed}--\eqref{eq:nr-conventional-space}, using the conventional adjoint instead would introduce $C/M$ and $D/M$ in place of these couplings. These are the combinations appearing in the treatment of Bufalo and Xavier~\cite{PLB860:139167:2025}. Equation~\eqref{eq:physical-born-operator} determines the effective nonrelativistic interaction with the prescribed external field. However, interpreting individual contributions as independent electromagnetic moments requires examining their operator structure and observable consequences.

\section{Electromagnetic observables and their physical interpretation}
\label{sec:electromagnetic-observables}

\subsection{Pure vector coupling and physical equivalence}
\label{subsec:pure-vector-equivalence}

The consequences of the similarity transformation are particularly transparent when the axial-vector coupling is absent. Setting $g_a=0$ in Eq.~\eqref{eq:hermitian-hamiltonian}, the transformed Hamiltonian becomes
\begin{equation}
h_v=\bm\alpha\cdot(\mathbf p-g_v\mathbf A)+\beta M+g_v\phi\,.
\label{eq:pure-vector-dirac-hamiltonian}
\end{equation}
This is the ordinary minimally coupled Dirac Hamiltonian with fermion mass $M$. Since the spacetime-independent transformation $\Omega$ commutes with the vector interaction, the equivalence holds for the full one-particle Hamiltonian in the prescribed real external field. This use of the similarity transformation builds on the established Hermitian representation of the non-Hermitian Dirac mass~\cite{JPA48:185403:2015,PRD106:065003:2022}.

The distinction between the physical and conventional spinor duals shows how the apparent additional couplings arise. For the vector vertex, Eqs.~\eqref{eq:metric-amplitude-equivalence} and \eqref{eq:nr-conventional-transformed} give
\begin{equation}
\widetilde{\bar u}_{s'}(p')\gamma^\mu u_s(p)
=\bar U_{s'}(p')\gamma^\mu U_s(p)\,.
\label{eq:pure-vector-metric-dual}
\end{equation}
\begin{equation}
\bar u_{s'}(p')\gamma^\mu u_s(p)
=\bar U_{s'}(p')\gamma^\mu
\left(\frac{m}{M}-\frac{\mu}{M}\gamma^5\right)U_s(p)\,.
\label{eq:pure-vector-conventional-dual}
\end{equation}
Equation~\eqref{eq:pure-vector-conventional-dual} contains an axial-vector admixture proportional to $-\mu/M$, although the interaction itself is purely vectorial. In the conventional-adjoint reduction of Sec.~\ref{subsec:nonrelativistic-currents}, this corresponds to $C=mg_v$ and $D=-\mu g_v$. The metric-compatible dual instead gives Eq.~\eqref{eq:pure-vector-metric-dual}, for which the interaction remains proportional only to $g_v$. Thus the admixture is a consequence of the choice of left spinor, not an independent coupling generated by the axial mass.

An observable illustration is provided by elastic scattering from a static Coulomb potential, $\phi(\mathbf r)=Q/(4\pi r)$, with $\mathbf A=0$ and $\widetilde\phi(\mathbf q)=Q/\mathbf q^2$. Let $p=|\mathbf p|=|\mathbf p'|$ and $E=\sqrt{p^2+M^2}$, and denote the scattering angle by $\vartheta$, so that $\mathbf q^2=4p^2\sin^2(\vartheta/2)$. Using the standard positive-energy spin sums, the spin-averaged temporal vector bilinear is
\begin{equation}
\begin{aligned}
\frac12\sum_{s,s'}\bigl|\bar U_{s'}(p')\gamma^0U_s(p)\bigr|^2
=4E^2\left(1-\frac{p^2}{E^2}\sin^2\frac{\vartheta}{2}\right)\,.
\end{aligned}
\label{eq:pure-vector-spin-averaged}
\end{equation}
With the physical incident flux established in Sec.~\ref{subsec:metric-amplitudes}, the first Born approximation then gives
\begin{equation}
\frac{d\sigma}{d\Omega}
=\left(\frac{g_vQ}{4\pi}\right)^2
\frac{E^2}{4p^4\sin^4(\vartheta/2)}
\left(1-\frac{p^2}{E^2}\sin^2\frac{\vartheta}{2}\right)\,.
\label{eq:pure-vector-mott}
\end{equation}
This is the usual Mott result for scattering by a fixed Coulomb source, with the physical fermion mass $M$. The axial mass parameter can affect the kinematics through $M=\sqrt{m^2-\mu^2}$, but produces no separate electric or magnetic coupling in this limit.

Bufalo and Xavier report axial-mass-dependent electric-dipole and toroidal coefficients that remain nonzero in the limit $g_a\to0$~\cite{PLB860:139167:2025}. Equations~\eqref{eq:pure-vector-dirac-hamiltonian}--\eqref{eq:pure-vector-mott} instead show that, when transition amplitudes are evaluated with the physical inner product, the pure-vector sector has the electromagnetic observables of an ordinary Dirac fermion of mass $M$ and charge $g_v$. An independent moment induced solely by $\mu$ therefore cannot be inferred from the conventional-adjoint coefficients in this external-field setting. The case of a genuine axial-vector interaction, $g_a\ne0$, requires a separate analysis.

\subsection{Axial coupling and electromagnetic current conservation}
\label{subsec:axial-current-conservation}

The pure-vector limit establishes that the axial mass does not generate an independent electromagnetic coupling when the physical inner product is used. For $g_a\ne0$, however, the Hermitian Hamiltonian in Eq.~\eqref{eq:hermitian-hamiltonian} retains a genuine axial-vector interaction. Its interpretation requires distinguishing the conserved probability current $J_\eta^\mu$ from the current that multiplies the external potential, as established in Sec.~\ref{subsec:currents-duals}. In particular, conservation of the former does not imply that the latter can be treated as a conserved electromagnetic current.

This distinction can be tested directly in the physical scattering amplitude. Extending the momentum transfer defined in Sec.~\ref{subsec:metric-amplitudes} to $q^\mu=p'^\mu-p^\mu$, let the external spinors satisfy $(\slashed p-M)U_s(p)=0$ and $\bar U_{s'}(p')(\slashed p'-M)=0$. Since $\slashed q=\slashed p'-\slashed p$, the contraction of the vector current contains two terms that are equal by the on-shell Dirac equations, $\bar U_{s'}(p')\slashed p' U_s(p)=M\bar U_{s'}(p')U_s(p)=\bar U_{s'}(p')\slashed p U_s(p)$. Their difference therefore vanishes:
\begin{equation}
q_\mu\bar U_{s'}(p')\gamma^\mu U_s(p)=0\,.
\label{eq:axial-vector-ward}
\end{equation}
For the axial-vector current, the anticommutation relation $\slashed p\gamma^5=-\gamma^5\slashed p$ changes the sign of the incoming contribution. Applying the same on-shell equations, the two mass terms now add, giving
\begin{equation}
q_\mu\bar U_{s'}(p')\gamma^\mu\gamma^5 U_s(p)
=2M\bar U_{s'}(p')\gamma^5U_s(p)\,.
\label{eq:axial-axial-ward}
\end{equation}
For the full interaction vertex, $\Gamma^\mu=g_v\gamma^\mu+g_a\gamma^\mu\gamma^5$, the vector contribution vanishes by Eq.~\eqref{eq:axial-vector-ward}, whereas the axial contribution is determined by Eq.~\eqref{eq:axial-axial-ward}. Using the metric-compatible amplitude relation in Eq.~\eqref{eq:metric-amplitude-equivalence}, we obtain
\begin{equation}
q_\mu\widetilde{\bar u}_{s'}(p')\Gamma^\mu u_s(p)
=2Mg_a\bar U_{s'}(p')\gamma^5U_s(p)\,.
\label{eq:axial-physical-ward}
\end{equation}
This is the on-shell counterpart of the interaction-current divergence in Eq.~\eqref{eq:interaction-current-divergence}. The similarity transformation removes the mixing of vector and axial coefficients associated with the conventional adjoint, but it does not eliminate the nonzero divergence of a genuine axial-vector coupling for a massive fermion.

The consequence becomes explicit if the prescribed potential is interpreted as an electromagnetic gauge potential. For a time-independent gauge function $\Lambda(\mathbf x)$, the transformation $\mathbf A\mapsto\mathbf A+\bm\nabla\Lambda$ gives $\delta\widetilde{\mathbf A}(\mathbf q)=i\mathbf q\,\widetilde\Lambda(\mathbf q)$. Since $\widetilde A_\mu=(\widetilde\phi,-\widetilde{\mathbf A})$ and $q^0=0$ for elastic scattering, this is equivalent to $\delta\widetilde A_\mu(\mathbf q)=iq_\mu\widetilde\Lambda(\mathbf q)$. Inserting this variation into the Born kernel of Eq.~\eqref{eq:physical-born-kernel}, with the external spinors unchanged, gives
\begin{equation}
\delta_\Lambda\mathcal K_{\eta,s's}
=\frac{i\widetilde\Lambda(\mathbf q)}
{\sqrt{2E_{\mathbf p'}\,2E_{\mathbf p}}}\,
q_\mu\bar U_{s'}(p')\Gamma^\mu U_s(p)\,.
\label{eq:axial-gauge-shift}
\end{equation}
The gauge variation in Eq.~\eqref{eq:axial-gauge-shift} is governed by the longitudinal contraction of the interaction vertex. Using Eq.~\eqref{eq:axial-physical-ward}, we find that it is proportional to $2Mg_a\,\bar U_{s'}(p')\gamma^5U_s(p)$ and is therefore generally nonzero when $Mg_a\ne0$. Thus, while the axial interaction is Hermitian in the transformed one-particle theory, the isolated massive axial-vector vertex is not by itself a conserved electromagnetic vertex. Treating the external field as a gauge field would require additional structure to establish gauge invariance; no such completion is assumed in the prescribed-background model considered here.

This distinction also matters when assigning electromagnetic moments to individual terms in the nonrelativistic Hamiltonian. For comparison, the transverse axial tensor $(q^2\gamma^\mu-q^\mu\slashed q)\gamma^5$ appearing in electromagnetic anapole form-factor decompositions has vanishing contraction with $q_\mu$ by construction~\cite{RMP87:531:2015}. It is therefore not equivalent to the bare axial vertex $\gamma^\mu\gamma^5$.

\subsection{Electrostatic interaction and electric-dipole interpretation}
\label{subsec:electrostatic-edm}

The electrostatic sector provides a direct test of whether the spin-dependent interaction in the non-Hermitian model represents an independent electric-dipole moment. For a real, static scalar potential, we set $\mathbf A=0$ and $\mathbf E=-\bm\nabla\phi$. Specializing the normalized physical Born kernel of Eq.~\eqref{eq:physical-born-kernel} and using the temporal bilinears in Eqs.~\eqref{eq:nr-vector-time} and \eqref{eq:nr-axial-time}, we obtain
\begin{equation}
\begin{aligned}
\mathcal K_{\eta,s's}^{\phi}
=\xi_{s'}^\dagger\!\left(g_v+\frac{g_a}{2M}
\bm\sigma\cdot\mathbf P\right)\!\xi_s\,
\widetilde\phi(\mathbf q)\,.
\end{aligned}
\label{eq:edm-physical-electrostatic-kernel}
\end{equation}
Here $\mathbf P=\mathbf p'+\mathbf p$ and $\mathbf q=\mathbf p'-\mathbf p$ are the momentum sum and transfer, respectively. The first term describes the vector electrostatic interaction, while the spin dependence arises from the axial coupling. In position space, the latter is represented by
\begin{equation}
V_\phi^{(a)}=\frac{g_a}{2M}\{\bm\sigma\cdot\mathbf p,\phi\}\,.
\label{eq:axial-physical-electrostatic-operator}
\end{equation}
Here $\mathbf p=-i\bm\nabla$ is the momentum operator. The two orderings in the anticommutator yield the momentum sum $\mathbf P$ between plane-wave states, reproducing the axial contribution to Eq.~\eqref{eq:edm-physical-electrostatic-kernel}.

For real $g_a$ and $\phi$, the anticommutator in Eq.~\eqref{eq:axial-physical-electrostatic-operator} is Hermitian. Although the identity in Eq.~\eqref{eq:axial-electrostatic-anticommutator} contains a contribution proportional to $i\bm\sigma\cdot\mathbf E$, that contribution is anti-Hermitian when isolated from its momentum-dependent partner. The complete axial interaction, rather than the electric-field term alone, therefore determines the physical operator.

Its discrete symmetries provide a further distinction from a permanent electric-dipole moment. Parity reverses $\mathbf p$ but leaves $\bm\sigma$ unchanged, so Eq.~\eqref{eq:axial-physical-electrostatic-operator} is parity odd. Time reversal changes the signs of both $\mathbf p$ and $\bm\sigma$, making the complete operator time-reversal even. By contrast, the Hermitian dipole coupling $-d\,\bm\sigma\cdot\mathbf E$, for real $d$, is odd under both transformations~\cite{AP318:119:2005}. The time-reversal classification includes the antiunitary transformation of $i$, and the parity classification refers to the simultaneous transformation of the external potential. Thus the axial interaction in Eq.~\eqref{eq:axial-physical-electrostatic-operator} cannot be identified with a permanent electric-dipole coupling. It vanishes in the pure-vector limit $g_a=0$; for $g_a\ne0$, the nontransversality established in Sec.~\ref{subsec:axial-current-conservation} also precludes identifying it, without additional gauge-invariant structure, with a separately conserved electromagnetic dipole vertex.

We now compare the physical interaction with the electric-dipole term identified by Bufalo and Xavier~\cite{PLB860:139167:2025}. Replacing the physical dual by the conventional Dirac adjoint, while keeping the same nonrelativistic expansion and Born normalization, gives from Eq.~\eqref{eq:nr-conventional-time}
\begin{equation}
\begin{aligned}
\mathcal K_{{\rm D},s's}^{\phi}
=\xi_{s'}^\dagger\!\left(\frac{C}{M}+\frac{D}{2M^2}
\bm\sigma\cdot\mathbf P\right)\!\xi_s\,
\widetilde\phi(\mathbf q)\,,
\end{aligned}
\label{eq:edm-conventional-electrostatic-kernel}
\end{equation}
Here $C=mg_v-\mu g_a$ and $D=mg_a-\mu g_v$, as defined in Sec.~\ref{subsec:nonrelativistic-currents}. Unlike the physical result in Eq.~\eqref{eq:edm-physical-electrostatic-kernel}, the conventional adjoint mixes the original couplings, although the spin-dependent contribution still involves the momentum sum $\mathbf P$.

In Eq.~(15) of Bufalo and Xavier~\cite{PLB860:139167:2025}, the coefficient multiplying $i\mathbf S\cdot\mathbf E$ is $2D/M^2$. With $\mathbf S=\bm\sigma/2$, the term identified there as an electric-dipole interaction reads
\begin{equation}
V_{\mathrm{EDM}}^{\mathrm{BX}}
=\frac{iD}{M^2}\bm\sigma\cdot\mathbf E\,.
\label{eq:edm-bx-isolated-operator}
\end{equation}
For $\mathbf E=-\bm\nabla\phi$, the Fourier convention of Eq.~\eqref{eq:metric-born-element} gives $\widetilde{\mathbf E}(\mathbf q)=-i\mathbf q\,\widetilde\phi(\mathbf q)$. The momentum-space kernel associated with Eq.~\eqref{eq:edm-bx-isolated-operator} is therefore
\begin{equation}
\begin{aligned}
\mathcal K_{\mathrm{EDM},s's}^{\mathrm{BX}}
=\frac{D}{M^2}\,\xi_{s'}^\dagger
\bm\sigma\cdot\mathbf q\,\xi_s\,
\widetilde\phi(\mathbf q)\,.
\end{aligned}
\label{eq:edm-bx-momentum-kernel}
\end{equation}
The isolated electric-field contribution in Eq.~\eqref{eq:edm-bx-momentum-kernel} depends on $\mathbf q$, in contrast to the spin-dependent contribution in Eq.~\eqref{eq:edm-conventional-electrostatic-kernel}, which involves $\mathbf P$. For elastic backscattering, $\mathbf p'=-\mathbf p$ makes $\mathbf P=0$ but leaves $\mathbf q=-2\mathbf p$ nonzero. The isolated electric-field term therefore does not reproduce the complete conventional spin-dependent Born matrix element.

The contribution proportional to $\bm\sigma\cdot\mathbf P$ in Eq.~\eqref{eq:edm-conventional-electrostatic-kernel} is the plane-wave matrix element of $D\{\bm\sigma\cdot\mathbf p,\phi\}/(2M^2)$. Both orderings are required to obtain the dependence on $\mathbf P$ and preserve Hermiticity. Isolating the electric-field contribution instead produces a term proportional to $\mathbf q$. The coefficient of the electric-field term in Eq.~\eqref{eq:edm-bx-isolated-operator} is also twice that obtained from the corresponding contribution in this anticommutator. Moreover, Eq.~\eqref{eq:edm-bx-isolated-operator} is anti-Hermitian for real $D$ and $\mathbf E$, unlike a physical Hermitian EDM interaction. These are distinct issues: the conventional adjoint changes the apparent couplings, while isolating an electric-field term changes the operator itself. The metric-compatible construction resolves the first, and the mismatch of the momentum structures establishes the second independently.

\subsection{Magnetic interaction and toroidal-moment interpretation}
\label{subsec:magnetic-toroidal}

The magnetic part of the interaction can be examined with the same distinction between the physical and conventional spinor duals. With $\phi=0$, the nonrelativistic operator in Eq.~\eqref{eq:physical-born-operator} becomes
\begin{equation}
\begin{aligned}
V_{B}={}&-\frac{g_v}{2M}\sum_i\{p_i,A_i\}
-\frac{g_v}{2M}\bm\sigma\cdot\mathbf B
-g_a\bm\sigma\cdot\mathbf A\,.
\end{aligned}
\label{eq:toroidal-physical-magnetic-operator}
\end{equation}
For a uniform magnetic field, we choose the symmetric gauge $\mathbf A=\frac12\mathbf B\times\mathbf r$. Since this potential is divergence-free, the symmetrized momentum coupling becomes $\sum_i\{p_i,A_i\}=2\mathbf A\cdot\mathbf p=\mathbf L\cdot\mathbf B$, where $\mathbf L=\mathbf r\times\mathbf p$. In the same gauge, $\bm\sigma\cdot\mathbf A=\frac12(\mathbf r\times\bm\sigma)\cdot\mathbf B$. With $\mathbf S=\bm\sigma/2$, Eq.~\eqref{eq:toroidal-physical-magnetic-operator} therefore gives
\begin{equation}
V_B^{\mathrm{sym}}=-\frac{g_v}{2M}(\mathbf L+2\mathbf S)\cdot\mathbf B-\frac{g_a}{2}(\mathbf r\times\bm\sigma)\cdot\mathbf B\,.
\label{eq:toroidal-physical-symmetric-gauge}
\end{equation}
The usual orbital and spin interactions thus retain their Dirac coefficients, with charge $g_v$ and mass $M$. The remaining term is the original axial coupling $-g_a\bm\sigma\cdot\mathbf A$ expressed in this gauge; in particular, it vanishes when $g_a=0$, even for nonzero $\mu$.

Under parity and time reversal, with the external electromagnetic fields transformed accordingly, the orbital and spin interactions in Eq.~\eqref{eq:toroidal-physical-symmetric-gauge} are even under both transformations. In contrast, the axial contribution proportional to $(\mathbf r\times\bm\sigma)\cdot\mathbf B$ is parity odd and time-reversal even, since $\mathbf r$ changes sign under parity, whereas both $\bm\sigma$ and $\mathbf B$ change sign under time reversal.

Writing the axial coupling in terms of $(\mathbf r\times\bm\sigma)\cdot\mathbf B$ in Eq.~\eqref{eq:toroidal-physical-symmetric-gauge} does not remove its dependence on the vector potential. The same magnetic field can be described by $\mathbf A+\bm\nabla\Lambda$, under which the axial term in Eq.~\eqref{eq:toroidal-physical-magnetic-operator} changes by $-g_a\bm\sigma\cdot\bm\nabla\Lambda$. As shown in Sec.~\ref{subsec:axial-current-conservation}, the massive axial vertex is not transverse, and gauge invariance of its isolated coupling cannot be assumed in the prescribed-background model. Thus the coefficient of this term in Eq.~\eqref{eq:toroidal-physical-symmetric-gauge} does not by itself define a gauge-independent magnetic observable.

We now compare the physical interaction with the toroidal-moment interpretation of Bufalo and Xavier~\cite{PLB860:139167:2025}. Applying the spatial matrix element of Eq.~\eqref{eq:nr-conventional-space} with the Born normalization of Eq.~\eqref{eq:physical-born-kernel} in the same symmetric gauge gives
\begin{equation}
V_{B,\mathrm D}^{\mathrm{sym}}=-\frac{C}{2M^2}(\mathbf L+2\mathbf S)\cdot\mathbf B-\frac{D}{2M}(\mathbf r\times\bm\sigma)\cdot\mathbf B\,,
\label{eq:toroidal-conventional-magnetic-operator}
\end{equation}
where $C=mg_v-\mu g_a$ and $D=mg_a-\mu g_v$ were defined in Sec.~\ref{subsec:nonrelativistic-currents}. Bufalo and Xavier define $\mathbf T=\frac12\mathbf r\times\mathbf m_{\mathrm{mag}}$, with $\mathbf m_{\mathrm{mag}}=g_Sg_v\mathbf S/(2M)$, in their Eq.~(16). In this notation, the term called toroidal in their Eq.~(15) is
\begin{equation}
V_T^{\mathrm{BX}}=-\frac{4D}{g_Sg_v}\,\mathbf T\cdot\mathbf B=-\frac{D}{2M}(\mathbf r\times\bm\sigma)\cdot\mathbf B\,.
\label{eq:toroidal-bx-operator}
\end{equation}
The first expression assumes $g_Sg_v\ne0$, as in the quoted definition, while the second remains well defined after the cancellation of these factors. The agreement with the last term of Eq.~\eqref{eq:toroidal-conventional-magnetic-operator} identifies the proposed toroidal contribution as a rewriting of $-D\bm\sigma\cdot\mathbf A/M$ for this particular vector potential.

For another potential with the same magnetic field, the conventional axial term $-D\bm\sigma\cdot\mathbf A/M$ changes by $-D\bm\sigma\cdot\bm\nabla\Lambda/M$. Its expression as $\mathbf T\cdot\mathbf B$ therefore cannot establish an independent, gauge-invariant toroidal moment. In particular, the bare axial coupling differs from the transverse anapole form-factor structure~\cite{RMP87:531:2015}.

For a purely vector coupling the physical interaction is the standard Pauli magnetic coupling, without a toroidal term induced by $\mu$. When $g_a\ne0$, the axial interaction persists, but the prescribed-background model does not by itself supply an independent electromagnetic toroidal form factor. This conclusion does not exclude additional gauge-invariant interactions in a suitably completed theory.

\section{Phenomenological implications}
\label{sec:phenomenological-implications}

\subsection{Hydrogen spectroscopy and the physical mass}
\label{subsec:hydrogen-physical-mass}

The spectroscopic content of the model is most directly understood from the parameters that enter its Hermitian Hamiltonian. Equation~\eqref{eq:hermitian-hamiltonian} shows that, for fixed vector and axial-vector couplings and prescribed external fields, the original mass parameters $m$ and $\mu$ occur only through $M=\sqrt{m^2-\mu^2}$. This is an exact property of the one-particle Hamiltonian, not a consequence of the nonrelativistic approximation. To examine its implications for bound states, consider a static point source with $\mathbf A=0$ and $\phi_C(r)=-Zg_v/r$, where $g_v\ne0$ fixes the Coulomb normalization. The physical spectral problem is then governed by
\begin{equation}
 h_C=\bm\alpha\cdot\mathbf p+\beta M
 -\frac{Zg_v}{r}(g_v+g_a\gamma^5)\,.
\label{eq:hydrogen-physical-coulomb-hamiltonian}
\end{equation}
Consequently, any two pairs $(m,\mu)$ in the real-mass regime that give the same $M$, with the same couplings and background, lead to the same Hamiltonian and bound-state spectrum in the physical representation. Spectroscopy alone therefore cannot resolve $m$ and $\mu$ separately within this model.

The purely vectorial limit provides a complete reference spectrum rather than only its leading Coulomb approximation. Setting $g_a=0$ in Eq.~\eqref{eq:hydrogen-physical-coulomb-hamiltonian} gives the standard Dirac--Coulomb problem with mass $M$ and attractive strength $\zeta=Zg_v^2$. For a fixed point nucleus in the subcritical regime, the positive-energy bound states have energies~\cite{PR342:63:2001}
\begin{equation}
\varepsilon_{n\kappa}^{(v)}=M\!\left[1+
\frac{\zeta^2}{\bigl(n-|\kappa|+\sqrt{\kappa^2-\zeta^2}\bigr)^2}
\right]^{-1/2}\!,
\label{eq:hydrogen-dirac-spectrum}
\end{equation}
where $n$ is the principal quantum number and $\kappa$ the Dirac angular-momentum quantum number. The energy includes the rest mass; expanding the binding energy for $\zeta\ll1$ yields
\begin{equation}
\varepsilon_{n\kappa}^{(v)}-M
=-\frac{M\zeta^2}{2n^2}+O(M\zeta^4)\,.
\label{eq:hydrogen-dirac-nonrelativistic-limit}
\end{equation}
Thus both the leading spectrum and the relativistic fine structure depend on the non-Hermitian mass parametrization only through $M$. In particular, once $M$ is identified with the physical electron mass, varying $\mu$ while holding $M$ fixed produces no additional pure-vector spectroscopic shift.

A genuine axial-vector coupling changes the bound-state problem, but it does not restore a separate dependence on $m$ or $\mu$. In the prescribed Coulomb background, its perturbation is $g_a\gamma^5\phi_C$, whose leading Pauli reduction is the spin-dependent anticommutator $g_a\{\bm\sigma\cdot\mathbf p,\phi_C\}/(2M)$ already derived in Eq.~\eqref{eq:physical-born-operator}. Because $\phi_C$ is a central scalar potential while $\gamma^5$ is odd under spatial parity, the parity operator $\mathcal P$ relates the two signs of the axial coupling according to
\begin{equation}
\mathcal P\,h_C(g_a)\,\mathcal P^{-1}=h_C(-g_a)\,.
\label{eq:hydrogen-axial-parity-relation}
\end{equation}
In a nondegenerate level of the unperturbed Dirac--Coulomb Hamiltonian, the state can be chosen with definite parity, and its diagonal axial matrix element consequently vanishes:
\begin{equation}
\delta\varepsilon_{\nu}^{(1)}
=g_a\langle\nu|\gamma^5\phi_C|\nu\rangle=0\,.
\label{eq:hydrogen-axial-parity-diagonal}
\end{equation}
This result does not imply that the axial interaction is spectroscopically inert. Being rotationally scalar but parity odd, it can connect opposite-parity states with the same total angular momentum and its projection. Such states are degenerate for some levels of the ideal Dirac--Coulomb problem, notably $2S_{1/2}$ and $2P_{1/2}$, so ordinary nondegenerate perturbation theory cannot be applied to them. Writing $\mathcal V_{n\kappa}=\langle n,\kappa,j,m_j|\gamma^5\phi_C|n,-\kappa,j,m_j\rangle$, diagonalization within an opposite-parity degenerate pair gives the conditional first-order shifts
\begin{equation}
\delta\varepsilon_{\pm}^{(1)}=\pm|g_a\mathcal V_{n\kappa}|\,.
\label{eq:hydrogen-axial-degenerate-mixing}
\end{equation}
The size of this effect depends on the actual radial matrix element and on the treatment of the atomic degeneracy; Eq.~\eqref{eq:hydrogen-axial-degenerate-mixing} is not an experimental prediction without those ingredients.

The distinction between this prescribed-background spectral problem and precision hydrogen spectroscopy is essential. Nuclear recoil replaces the infinite-nuclear-mass approximation already at leading order, while radiative, relativistic, and nuclear-structure corrections are required for comparisons at modern experimental precision~\cite{PR342:63:2001}. Moreover, as established in Sec.~\ref{subsec:axial-current-conservation}, the isolated massive axial vertex is not a conserved electromagnetic vertex. Its formal bound-state contributions in a chosen external potential cannot, without a gauge-invariant completion, be interpreted as gauge-independent electromagnetic level shifts. The robust spectroscopic conclusion is therefore that, for fixed couplings and external fields, the mass parameters $m$ and $\mu$ enter the bound-state spectrum only through $M$, without being separately identifiable. Extracting $M$ from measured transitions also requires control of the interaction strengths and atomic corrections, while a quantitative constraint on $g_a$ would require both a consistent electromagnetic interaction and a complete atomic calculation.

\subsection{Electric and magnetic dipole constraints}
\label{subsec:dipole-precision-constraints}

Precision measurements of magnetic and electric dipole moments probe the static response of a fermion to a conserved electromagnetic current. To relate these measurements to the external-field operators of Sec.~\ref{sec:electromagnetic-observables}, one must first identify the corresponding on-shell electromagnetic form factors. With the overall vector coupling normalized to $g_v$, a conserved vertex for a fermion of physical mass $M$ can be written as~\cite{PESKIN1995,AP318:119:2005,RMP87:531:2015}
\begin{equation}
\Gamma^\mu_{\mathrm{em}}(p',p)=g_v\biggl[F_1\gamma^\mu+\frac{iF_2}{2M}\sigma^{\mu\nu}q_\nu+\frac{F_3}{2M}\sigma^{\mu\nu}q_\nu\gamma^5+\cdots\biggr],
\label{eq:dipole-precision-form-factors}
\end{equation}
where $q=p'-p$, $F_i\equiv F_i(q^2)$, and $F_1(0)=1$ fixes the charge normalization. In this convention $F_2(0)=(g_S-2)/2$ determines the anomalous magnetic moment, while $F_3(0)$ characterizes the electric-dipole form factor. The ellipsis includes other permitted structures, such as the transverse anapole term. The form factors in Eq.~\eqref{eq:dipole-precision-form-factors} are defined for a conserved electromagnetic interaction; this requirement is essential when examining an axial coupling.

For a purely vector coupling, the magnetic operator in Eq.~\eqref{eq:toroidal-physical-symmetric-gauge} has the standard Dirac coefficients, giving $g_S=2$ and hence $F_2^{(0)}(0)=0$ at tree level. The Hermitian equivalence established in Sec.~\ref{subsec:pure-vector-equivalence} further shows that, at fixed $M$, the non-Hermitian mass parameter $\mu$ does not induce an additional magnetic moment in the prescribed-field Hamiltonian. The measured anomalous moment, however, includes radiative contributions. Identifying a new contribution to $F_2(0)$ would require a calculation in a fully specified quantized interaction theory; equivalence of the one-particle Hamiltonians alone does not establish equality of their radiative corrections.

On the other hand, an electric-dipole constraint requires an interaction that is odd under both parity and time reversal~\cite{AP318:119:2005}. The pure-vector sector contains no such term induced by $\mu$. For $g_a\ne0$, the electrostatic operator in Eq.~\eqref{eq:axial-physical-electrostatic-operator} is parity odd but time-reversal even. Its coefficient therefore cannot be identified with the electric-dipole form factor $F_3(0)$ or converted directly into an EDM bound on $g_a$.

There is a further obstacle to assigning electromagnetic form factors to the axial sector. The on-shell Ward contraction in Eq.~\eqref{eq:axial-physical-ward} does not vanish for a massive fermion with a generic nonzero $g_a$. Consequently, the bare axial vertex does not meet the conservation condition assumed in Eq.~\eqref{eq:dipole-precision-form-factors}. A gauge-invariant completion and a calculation of the resulting observable would be required before magnetic-moment or EDM measurements could constrain that coupling as an electromagnetic interaction.

Quantitative limits would then have to follow from a definite prediction for the measured moment, compared with its applicable reference theory and experimental uncertainty. Within the prescribed-background model examined here, neither an independent $\mu$-dependent dipole correction nor a gauge-independent axial contribution to the static electromagnetic dipole form factors has been established. The precision of the existing measurements therefore does not, by itself, furnish separate bounds on $\mu$ or $g_a$.

\subsection{Toroidal moments and phenomenological bounds}
\label{subsec:toroidal-phenomenological-bounds}

A toroidal electromagnetic response of a spin-$1/2$ fermion must be characterized through a conserved current, rather than inferred from the coefficient of an interaction written in a particular vector potential. For on-shell fermions, the relevant parity-odd and time-reversal-even contribution is the transverse anapole vertex~\cite{RMP87:531:2015,PRD43:2956:1991},
\begin{equation}
\Gamma_A^\mu(q)=\mathcal A(q^2)
\left(q^2\gamma^\mu-q^\mu\slashed q\right)\gamma^5\,,
\label{eq:toroidal-anapole-vertex}
\end{equation}
where $q=p'-p$ and $\mathcal A(q^2)$ is a form factor with mass dimension $-2$. Its contraction with $q_\mu$ vanishes identically. This transversality distinguishes the anapole structure from the bare axial vertex examined in Sec.~\ref{subsec:axial-current-conservation}, even though both are odd under parity and even under time reversal.

At low momentum transfer, the corresponding local interaction can be expressed as
\begin{equation}
\mathcal L_A=c_A\,\bar\Psi\gamma^\mu\gamma^5\Psi\,
\partial^\nu F_{\nu\mu}\,,
\label{eq:toroidal-anapole-local-interaction}
\end{equation}
where $c_A$ is the effective anapole coefficient and $F_{\nu\mu}$ is the electromagnetic field tensor. In a source-free region, $\partial^\nu F_{\nu\mu}=0$, so this local interaction gives no response to a homogeneous static magnetic field there. With a conserved external source, Maxwell's equation relates $\partial^\nu F_{\nu\mu}$ to its current. The anapole contribution can then enter virtual-photon exchange: the factor $q^2$ in Eq.~\eqref{eq:toroidal-anapole-vertex} cancels the photon propagator pole, producing a contact-type interaction at low momentum transfer. Thus its absence as a uniform-field magnetic energy shift does not imply that anapole effects are absent from scattering or atomic parity-violating observables~\cite{ARNPS51:261:2001}.

These properties specify what is needed to constrain a toroidal interaction experimentally. A measurement must be related to a gauge-invariant amplitude at the momentum transfers and with the external currents relevant to that process. Furthermore, the coefficient assigned to an individual anapole form factor need not be separately gauge independent in a quantized electroweak theory; in general, the physical prediction may require other radiative contributions~\cite{PRD43:2956:1991}.

In the present prescribed-background model, the axial coupling $-g_a\bm\sigma\cdot\mathbf A$ of Eq.~\eqref{eq:toroidal-physical-magnetic-operator} is not the interaction in Eq.~\eqref{eq:toroidal-anapole-local-interaction}. Its representation in the symmetric gauge does not supply a value for $\mathcal A(q^2)$, and the nonconserved axial Ward contraction in Eq.~\eqref{eq:axial-physical-ward} prevents a direct electromagnetic identification. Consequently, no toroidal bound on $g_a$ follows from the operators calculated here, nor does such a bound distinguish $m$ and $\mu$ at fixed $M$. A quantitative constraint would require a gauge-consistent completion and a calculation of the complete observable, rather than an identification based on the appearance of a term proportional to $\mathbf B$.

\section{Conclusions}
\label{sec:conclusions}

In this Letter, we reexamined the electromagnetic interactions and phenomenological implications of a Dirac theory with a non-Hermitian mass term and vector--axial couplings, paying particular attention to the role of the physical inner product and the associated spinor dual.

We showed that the non-Hermitian Hamiltonian admits a positive metric and a similarity transformation to a Hermitian one-particle Hamiltonian with physical mass $M=\sqrt{m^2-\mu^2}$, in the regime $m^2>\mu^2$. Applying this framework consistently to the spinor dual and scattering amplitudes, we demonstrated that the apparent mixing between vector and axial couplings produced by the conventional Dirac adjoint is absent in the physical description. Consequently, for fixed couplings and prescribed external backgrounds, the parameters $m$ and $\mu$ enter the physical Hamiltonian only through $M$.

This distinction has direct consequences for electromagnetic observables. In the purely vectorial sector, we recovered the standard minimally coupled Dirac Hamiltonian and showed that the physical Born amplitude reproduces the Mott Coulomb cross section. The nonrelativistic reduction likewise yields the usual orbital and spin magnetic interactions, with no additional electromagnetic moment induced independently by $\mu$.

For a genuine axial-vector coupling, we found additional interactions, but their interpretation requires care. The physical electrostatic operator is Hermitian and odd under parity but even under time reversal, unlike a permanent electric-dipole interaction. Its magnetic counterpart can be written in a toroidal form in the symmetric gauge, although the underlying coupling remains explicitly dependent on the vector potential. Moreover, the massive axial vertex has a generally nonvanishing longitudinal contraction and cannot be identified directly with a conserved electromagnetic or transverse anapole vertex. Taken together, our results contradict the interpretation of the conventional-adjoint terms as independent electric-dipole and toroidal moments induced by the non-Hermitian mass parameter, as proposed by Bufalo and Xavier~\cite{PLB860:139167:2025}. This disagreement concerns their physical interpretation, not their formal appearance in the conventional-adjoint calculation.

We also examined what these results imply for precision measurements. In the hydrogenic spectrum, different pairs $(m,\mu)$ with the same $M$ cannot be distinguished at fixed couplings, while the possible axial mixing of atomic levels requires a dedicated calculation before any quantitative prediction can be made. Similarly, the magnetic, electric-dipole, and toroidal operators obtained in the prescribed-background model do not by themselves yield independent experimental bounds on $\mu$ or $g_a$.

A natural extension is therefore to formulate a gauge-consistent interacting theory in which electromagnetic form factors and radiative corrections can be calculated and compared with experiment. A more complete treatment of the axial contribution to atomic spectra, including the relevant level mixing and atomic corrections, would provide a complementary test. These developments would establish whether additional measurable signatures survive beyond the one-particle, prescribed-field setting considered here, without confusing representation-dependent coefficients with physical electromagnetic moments.

\section*{Funding}
This work was supported in part by means of funds provided by CNPq, Brazil, Grant Nos. 308172/2023-0 and CNPq/Universal/420896/2025-2, FAPEMA, and CAPES (Finance Code 001).

\section*{Declaration of competing interest}
The author declares that he has no known competing financial interests or personal relationships that could have appeared to influence the work reported in this paper.


\section*{Data availability}
No data was used for the research described in the article.




\bibliographystyle{elsarticle-num} 


\begin{thebibliography}{10}
\expandafter\ifx\csname url\endcsname\relax
  \def\url#1{\texttt{#1}}\fi
\expandafter\ifx\csname urlprefix\endcsname\relax\def\urlprefix{URL }\fi
\expandafter\ifx\csname href\endcsname\relax
  \def\href#1#2{#2} \def\path#1{#1}\fi

\bibitem{JMP43:3944:2002}
A.~Mostafazadeh, \href{https://doi.org/10.1063/1.1489072}{{Pseudo-Hermiticity}
  versus {PT}-symmetry {III}: {Equivalence} of pseudo-{Hermiticity} and the
  presence of antilinear symmetries}, J. Math. Phys. 43~(8) (2002) 3944--3951.
\newblock \href {https://doi.org/10.1063/1.1489072} {\path{doi:10.1063/1.1489072}}.

\bibitem{JPA59:03LT01:2026}
J.~Alexandre, M.~Dale, J.~Ellis, R.~Mason, P.~Millington,
  \href{https://doi.org/10.1088/1751-8121/ae2700}{Oscillation probabilities for
  a $\mathcal{PT}$-symmetric non-{Hermitian} two-state system}, J. Phys. A:
  Math. Theor. 59~(3) (2026) 03LT01.
\newblock \href {https://doi.org/10.1088/1751-8121/ae2700}
  {\path{doi:10.1088/1751-8121/ae2700}}.

\bibitem{PRD109:065012:2024}
E.~Sablevice, P.~Millington,
  \href{https://link.aps.org/doi/10.1103/PhysRevD.109.065012}{Poincar\'e
  symmetries and representations in pseudo-{Hermitian} quantum field theory},
  Phys. Rev. D 109 (2024) 065012.
\newblock \href {https://doi.org/10.1103/PhysRevD.109.065012}
  {\path{doi:10.1103/PhysRevD.109.065012}}.

\bibitem{PRD106:065003:2022}
J.~Alexandre, J.~Ellis, P.~Millington,
  \href{https://link.aps.org/doi/10.1103/PhysRevD.106.065003}{Discrete
  spacetime symmetries, second quantization, and inner products in a
  non-{Hermitian} {Dirac} fermionic field theory}, Phys. Rev. D 106 (2022)
  065003.
\newblock \href {https://doi.org/10.1103/PhysRevD.106.065003}
  {\path{doi:10.1103/PhysRevD.106.065003}}.

\bibitem{JHEP2015:111:2015}
J.~Alexandre, C.~M. Bender, P.~Millington,
  \href{https://doi.org/10.1007/JHEP11(2015)111}{Non-{Hermitian} extension of
  gauge theories and implications for neutrino physics}, J. High Energ. Phys.
  2015~(11) (2015) 111.
\newblock \href {https://doi.org/10.1007/JHEP11(2015)111}
  {\path{doi:10.1007/JHEP11(2015)111}}.

\bibitem{JPA48:185403:2015}
J.~Alexandre, C.~M. Bender,
  \href{https://doi.org/10.1088/1751-8113/48/18/185403}{{Foldy-Wouthuysen}
  transformation for non-{Hermitian} {Hamiltonians}}, J. Phys. A: Math. Theor.
  48~(18) (2015) 185403.
\newblock \href {https://doi.org/10.1088/1751-8113/48/18/185403}
  {\path{doi:10.1088/1751-8113/48/18/185403}}.

\bibitem{PRD96:065027:2017}
J.~Alexandre, P.~Millington, D.~Seynaeve,
  \href{https://link.aps.org/doi/10.1103/PhysRevD.96.065027}{Symmetries and
  conservation laws in non-{Hermitian} field theories}, Phys. Rev. D 96 (2017)
  065027.
\newblock \href {https://doi.org/10.1103/PhysRevD.96.065027}
  {\path{doi:10.1103/PhysRevD.96.065027}}.

\bibitem{PLB860:139167:2025}
R.~Bufalo, N.~{B. Xavier},
  \href{https://www.sciencedirect.com/science/article/pii/S0370269324007251}{On
  the presence of electric dipole and toroidal moments in non-{Hermitian}
  {QED}}, Phys. Lett. B 860 (2025) 139167.
\newblock \href {https://doi.org/10.1016/j.physletb.2024.139167}
  {\path{doi:10.1016/j.physletb.2024.139167}}.

\bibitem{EPJP140:279:2025}
D.~S. Cabral, A.~F. Santos, R.~Bufalo, N.~B. Xavier,
  \href{https://doi.org/10.1140/epjp/s13360-025-06229-9}{Non-{Hermitian}
  electron-positron annihilation under thermal effects}, Eur. Phys. J. Plus
  140~(4) (2025) 279.
\newblock \href {https://doi.org/10.1140/epjp/s13360-025-06229-9}
  {\path{doi:10.1140/epjp/s13360-025-06229-9}}.

\bibitem{JSAPC5:100324:2026}
D.~Cabral, A.~Santos, R.~Bufalo,
  \href{https://www.sciencedirect.com/science/article/pii/S3050480526000403}{Thermal
  {Bhabha} scattering under the influence of non-hermiticity effects}, J.
  Subat. Part. Cosmol. 5 (2026) 100324.
\newblock \href {https://doi.org/10.1016/j.jspc.2026.100324}
  {\path{doi:10.1016/j.jspc.2026.100324}}.

\bibitem{AP318:119:2005}
M.~Pospelov, A.~Ritz,
  \href{https://www.sciencedirect.com/science/article/pii/S0003491605000539}{Electric
  dipole moments as probes of new physics}, Ann. Phys. (N.Y.) 318~(1) (2005)
  119--169, special Issue.
\newblock \href {https://doi.org/10.1016/j.aop.2005.04.002}
  {\path{doi:10.1016/j.aop.2005.04.002}}.

\bibitem{RMP87:531:2015}
C.~Giunti, A.~Studenikin,
  \href{https://link.aps.org/doi/10.1103/RevModPhys.87.531}{Neutrino
  electromagnetic interactions: {A} window to new physics}, Rev. Mod. Phys. 87
  (2015) 531--591.
\newblock \href {https://doi.org/10.1103/RevModPhys.87.531}
  {\path{doi:10.1103/RevModPhys.87.531}}.

\bibitem{PESKIN1995}
M.~Peskin, D.~Schroeder,
  \href{https://books.google.com.br/books?id=EVeNNcslvX0C}{An {Introduction}
  {To} {Quantum} {Field} {Theory}}, Frontiers in Physics, Avalon Publishing,
  1995.

\bibitem{PR342:63:2001}
M.~{I. Eides}, H.~Grotch, V.~A. Shelyuto,
  \href{https://www.sciencedirect.com/science/article/pii/S0370157300000776}{Theory
  of light hydrogenlike atoms}, Phys. Rep. 342~(2) (2001) 63--261.
\newblock \href {https://doi.org/10.1016/S0370-1573(00)00077-6}
  {\path{doi:10.1016/S0370-1573(00)00077-6}}.

\bibitem{PRD43:2956:1991}
M.~J. Musolf, B.~R. Holstein,
  \href{https://link.aps.org/doi/10.1103/PhysRevD.43.2956}{Observability of the
  anapole moment and neutrino charge radius}, Phys. Rev. D 43 (1991)
  2956--2970.
\newblock \href {https://doi.org/10.1103/PhysRevD.43.2956}
  {\path{doi:10.1103/PhysRevD.43.2956}}.

\bibitem{ARNPS51:261:2001}
W.~C. Haxton, C.~E. Wieman,
  \href{https://www.annualreviews.org/content/journals/10.1146/annurev.nucl.51.101701.132458}{Atomic
  parity nonconservation and nuclear anapole moments}, Annu. Rev. Nucl. Part.
  Sci. 51~(Volume 51, 2001) (2001) 261--293.
\newblock \href {https://doi.org/10.1146/annurev.nucl.51.101701.132458}
  {\path{doi:10.1146/annurev.nucl.51.101701.132458}}.

\end{thebibliography}






\end{document}